\documentclass[12pt]{article}
\usepackage{tikz}
\usetikzlibrary{decorations.pathreplacing,arrows.meta}
\usepackage{amsmath,amssymb,amsthm}
\usepackage[margin=1in]{geometry}
\newtheorem{Lemma}{Lemma}
\newtheorem{lemma}{Lemma}
\newtheorem{proposition}{Proposition}
\newtheorem{corollary}{Corollary}

\begin{document}

\title{Anderson Localization on Horizontal  Quantum Graphs with Pendant Edges}
\author{Oleg Safronov}
\date{}
\maketitle

%\begin{center}
%Department of Mathematics and Statistics\\
%University of North Carolina at Charlotte\\
%Charlotte, NC, USA\\
%\texttt{osafrono@charlotteedu}
%\end{center}

\begin{abstract}
We establish Anderson localization for a semi-infinite quantum graph with pendant edges and Neumann boundary conditions at their terminal endpoints. More precisely, when the pendant lengths are given by \(L_n=n\), we prove that, for Lebesgue-almost every value of the coupling constant \(t\) in the rank-one perturbation, the corresponding operator has pure point spectrum with exponentially decaying eigenfunctions.
\end{abstract}

\section{Introduction}

\subsection{The Semi-Infinite Quantum Graph}

We consider a semi-infinite metric graph $\Gamma$ consisting
of a horizontal backbone with vertices   at   points
\[
n\in\mathbb{N}_0=\{0,1,2,\dots\}.
\]
Consecutive vertices $n$ and $n+1$ are connected by
horizontal edges $[n,n+1]$ of length one. At each vertex $n\geq1$,
we attach a finite vertical pendant edge $[n,n+iL_n]$ of length
$L_n>0$, whose terminal endpoint is $n+iL_n$, where $i$ is the imaginary unit.

 Thus, the graph
has a comb-like structure and extends indefinitely in the
positive horizontal direction.

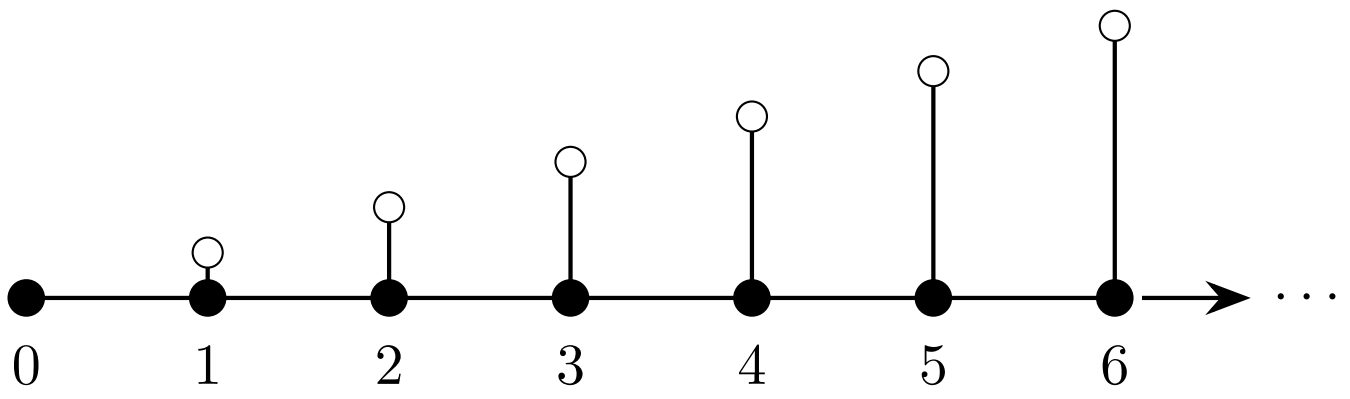
\begin{figure}[ht]
\centering
\begin{tikzpicture}[
    x=1.2cm, y=0.30cm,
    backbone/.style={thick},
    pendant/.style={thick},
    vertex/.style={circle,fill=black,inner sep=2.5pt},
    endpoint/.style={circle,draw,fill=white,inner sep=2pt},
    every node/.style={font=\small}
]

% Horizontal backbone: consecutive vertices are one unit apart
\draw[backbone] (0,0) -- (6,0);

% Backbone vertices
\foreach \x/\n in {0/0,1/1,2/2,3/3,4/4,5/5,6/6}{
    \node[vertex] at (\x,0) {};
    \node[below=5pt] at (\x,0) {$\n$};
}

% Pendant edges have exact lengths L_n=n.
% The y-coordinate is visually compressed by the TikZ y-scale.
\foreach \x/\L/\n in {
    1/1/1,
    2/2/2,
    3/3/3,
    4/4/4,
    5/5/5,
    6/6/6
}{
    \draw[pendant] (\x,0) -- (\x,\L);
    \node[endpoint] at (\x,\L) {};
}

% Horizontal edge-length labels omitted for a cleaner diagram.

% Continuation
\draw[-{Stealth[length=3mm]},thick]
(6.15,0) -- (6.75,0);
\node[right] at (6.75,0) {$\cdots$};

\end{tikzpicture}
\caption{The semi-infinite quantum graph $\Gamma$ with pendant lengths
$L_n=n$. The vertical scale is compressed for readability.}
\label{fig:quantum-comb}
\end{figure}

On each edge, the quantum Hamiltonian is the differential
operator
\[
H_0=-\frac{d^2}{dx^2}.
\]
The domain of $H_0$ consists of functions
whose restrictions to individual edges belong to the
corresponding Sobolev spaces $W^{2,2}$ and satisfy the
appropriate vertex and endpoint conditions.
The terminal endpoint of each pendant edge is free, and we
impose a Neumann boundary condition there.
We impose continuity of functions   from the  domain and Kirchhoff
conditions at all backbone vertices:
\[\notag
\sum_{e\in {\rm Out(n)}}\frac{\partial u(n)}{\partial e}=0.
\]
Here, $\frac{\partial}{\partial e}$ denotes differentiation in the
outgoing  direction from the point  $n$.

Since the quantum graph is semi-infinite, the vertex $n=0$ is a boundary vertex. In contrast to the interior vertices $n\geq1$, it is incident to only one horizontal edge. We impose the Neumann boundary condition at this endpoint:
\[\notag
u'(0)=0.
\]
 All   boundary conditions are incorporated naturally through the quadratic form of $H_0$:
\[
h_0[u]
=
\int_\Gamma |u'(x)|^2\,dx.
\]
We introduce a one-parameter family of self-adjoint operators by means of a rank-one perturbation of \(H_0\). Let \(\chi=\mathbf{1}_{[0,1]}\) denote the characteristic function of the horizontal edge \([0,1]\), and let \(P\) be the orthogonal projection onto the one-dimensional subspace spanned by \(\chi\). Since the edge has length one, \(\|\chi\|=1\). We define
\[
H_t=H_0+tP,\qquad t\in\mathbb R.
\]
Thus, \(H_t\) is a rank-one perturbation of the unperturbed quantum graph Hamiltonian \(H_0\).

Our main result is the following theorem.

\newtheorem{theorem}{Theorem}

\begin{theorem}
Let $\Gamma$ be the semi-infinite quantum graph with pendant lengths
\[
L_n=n,\qquad n\in\mathbb N.
\]
Then, for Lebesgue-almost every $t\in\mathbb R$, the operator $H_t$ has pure point spectrum. Its positive eigenvalues are dense in
\[
\mathbb R_+=[0,\infty).
\]
Moreover, the spectrum may contain one negative eigenvalue. All eigenfunctions decay exponentially along the graph. In particular, the spectral measure is purely atomic, and the eigenfunctions form a complete orthonormal basis of $L^2(\Gamma)$.
\end{theorem}

{\bf Remark (Density of the positive eigenvalues)}. The density of the positive eigenvalues in \(\mathbb R_+=[0,\infty)\) is a consequence of the fact that the pendant lengths satisfy \(L_n\to\infty\). Indeed, arbitrarily long pendant edges contain intervals on which one can construct normalized functions supported away from the vertices that approximate  solutions of
\[
-u''=Eu,\qquad E>0.
\]
By the Weyl criterion, this implies
\[
[0,\infty)\subset \sigma_{\mathrm{ess}}(H_0).
\]
Since \(H_t-H_0=tP\) is a rank-one perturbation, the essential spectrum is invariant under this perturbation. Consequently,
\[
[0,\infty)\subset \sigma_{\mathrm{ess}}(H_t).
\]
For almost every \(t\), the operator \(H_t\) has pure point spectrum by the main theorem. It follows that its positive eigenvalues are dense in \([0,\infty)\).
\subsection{Novelty of the Results}

The main challenge in our approach comes from the
energy-dependent nature of the Maryland model arising
from the quantum graph reduction. More precisely, the
frequency of the resulting model is
$
\alpha=k/\pi,
$
while its energy and coupling constant are given by
$
\mathcal{E}=2\cos k,$  and $\lambda=\sin k,
$
where $k^2=E$ is the spectral
energy of the original quantum graph.  
Thus, the
frequency and the energy of the effective discrete
operator are intrinsically linked.   Unlike the standard Maryland model, the parameters $\alpha$ and $\mathcal{E}$  cannot be chosen independently.  In particular, no
Diophantine condition on $\alpha$ can be assumed a
priori. Moreover, rational values of $k/\pi$ lead to
periodic models (with  solutions that do not decay),  making the arithmetic properties of
the spectral parameter an essential part of the
analysis.  

Our main technical contribution is the construction
of a full-measure set $\Omega\subset(0,\pi)$ (a set of $k$'s) on which
several small-divisor estimates hold simultaneously.
The estimates are designed to handle not only the
frequency $\alpha=k/\pi$, but also the
energy-dependent phase $\zeta_0(k)$ that enters the
Fourier representation of the eigenvalue equation.
Using the Borel--Cantelli lemma, we establish
subexponential lower bounds for the corresponding
small denominators, together with analogous bounds
for $|\cos(kn)|$. This carefully tailored arithmetic
construction makes it possible to control the
small-divisor problem without imposing a
Diophantine hypothesis on the frequency. It is
precisely this construction of $\Omega$ that
underlies our Fourier-analytic approach to
exponential localization.

A second difficulty is that the Fourier analysis is
naturally carried out on the full lattice $\mathbb Z$,
whereas the original quantum graph gives rise to a
half-line problem. To bridge this gap, we study the inhomogeneous equation
\[
(\mathcal H_k-2\cos k)u=\delta_0,
\]
where $\mathcal H_k$ is the Maryland operator with
frequency $\alpha=k/\pi$ and coupling constant
$\lambda=\sin k$.   For every $k\in\Omega$,
we construct a solution that decays exponentially as
$x\to+\infty$ and use it to obtain a Green function
representation for the half-line problem. The
resulting Green function estimates, combined with
the Simon--Wolff criterion, provide the final step
in establishing the localization properties of the
rank-one perturbed quantum graph.

\bigskip

{\bf Physical interpretation.} Although the quantum graph has a geometrically ordered structure, with pendant lengths increasing linearly along the backbone, 
the scattering experien-ced by a wave of wave number \(k\) are generally incommensurate with the underlying geometric spacing.  If \(k/\pi\) is rational, the effective sequence of  contributions of the  pendant edges    is periodic, whereas for irrational \(k/\pi\) it is quasiperiodic. Thus, despite the regularity of the graph, the  wave propagation depends sensitively on the spectral parameter. In particular, the same geometrically ordered structure can exhibit fundamentally different scattering behavior at different energies. This observation highlights the role of energy-dependent quasiperiodicity in the localization mechanism studied in this paper.

\section{Reduction to the Discrete Model}

Let $u$ satisfy
\[
-u''=k^2u
\]
on every edge of the quantum graph. We denote by $u_n=u(n)$
the value of $u$ at the vertex $n$.

On a horizontal edge of length one, the solution with
endpoint values $u_n$ and $u_{n+1}$ is
\[
u(x)=
\frac{\sin(k(n+1-x))}{\sin k}u_n
+
\frac{\sin(k(x-n))}{\sin k}u_{n+1}.
\]
Consequently, the outward derivative at the vertex $n$ is
\[
\partial_{\mathrm{out}}u(n)
=
\frac{k}{\sin k}
\bigl(u_{n+1}-\cos k\,u_n\bigr).
\]
Similarly, the outward derivative along the horizontal edge
joining $n-1$ to $n$ is
\[
\partial_{\mathrm{out}}u(n)
=
\frac{k}{\sin k}
\bigl(u_{n-1}-\cos k\,u_n\bigr).
\]

Now consider the pendant edge of length $L_n$, attached
at the vertex $n$, with a Neumann condition at its free
endpoint. Using a coordinate $s\in[0,L_n]$ measured
from the vertex, the solution is
\[
u(s)=u_n\frac{\cos(k(L_n-s))}{\cos(kL_n)}.
\]
Thus, its outward derivative at $n$ is
\[
\partial_{\mathrm{out}}u(n)
=k\tan(kL_n)u_n.
\]

The Kirchhoff condition at the vertex $n$ requires the
sum of the three outward derivatives to vanish. Hence,
\[
\begin{aligned}
&\frac{k}{\sin k}
\bigl(u_{n+1}+u_{n-1}-2\cos k\,u_n\bigr)\\
&\qquad +k\tan(kL_n)u_n=0.
\end{aligned}
\]
Dividing by $k/\sin k$, we obtain the discrete equation
\begin{equation}
u_{n+1}+u_{n-1}
-\bigl(2\cos k-\sin k\tan(kL_n)\bigr)u_n=0.
\notag
\end{equation}
For the choice $L_n=n$, this becomes
\begin{equation}
u_{n+1}+u_{n-1}
+\sin k\tan(kn)u_n
=2\cos k\,u_n.
\label{eq:maryland}
\end{equation}

\subsection{Connection to the Maryland Model}

The equation
\begin{equation}
u_{n+1}+u_{n-1}
+\lambda\tan\big(\pi(\theta+n\alpha)\big)u_n,
=\mathcal{E}u_n\qquad n\in{\Bbb Z},
\label{eq:-maryland}
\end{equation}
is known as the Maryland model  introduced by Fishman, Grempel, and Prange \cite{Grempel1982}. Its spectral properties were subsequently studied in detail by Simon \cite{Simon1985}, who established the important role played by the arithmetic properties of the frequency $\alpha$ in determining the spectral type.

More recently, Jitomirskaya and Liu \cite{JitomirskayaLiu2017} obtained a precise characterization of the arithmetic spectral transitions of the Maryland model, 
describing the spectral decomposition in terms of an arithmetic index associated with the frequency $\alpha$ and phase $\theta$.   In particular, their results provide a detailed description of the competition between the Lyapunov exponent and the arithmetic properties of the model. 
Jitomirskaya and Yang \cite{JitomirskayaYang2021} subsequently developed a constructive approach to proving pure point spectrum for the Maryland model with Diophantine frequencies.

These results provide the spectral-theoretic background for the discrete equation arising in our quantum graph problem. However, an important difference is that the parameters of the effective Maryland model are not independent in our setting.

Equation \eqref{eq:maryland} is a special case of
\eqref{eq:-maryland}, with frequency
$\alpha=k/\pi$, energy $\mathcal{E}=2\cos k$, and phase
$\theta=0$. The main difficulty in applying results for the
Maryland model to our problem is that both $\alpha$ and
$\lambda$ depend on the spectral parameter $k$.

The exact Lyapunov exponent for the Maryland model, in the
case of irrational $\alpha$, was computed by Fishman,
Grempel, and Prange  \cite{Grempel1982}.  We do not need to introduce the
Lyapunov exponent in detail here. Instead, we use the
following function 
\begin{equation} \label{eq:maryland-LE}
\gamma_\lambda(\mathcal E)
=
\operatorname{arcosh}
\left(
\frac{
\sqrt{(2+\mathcal E)^2+\lambda^2}
+
\sqrt{(2-\mathcal E)^2+\lambda^2}
}{4}
\right).
\end{equation}
which
coincides with the Lyapunov exponent.

\paragraph{Application to our model.}

In our setting, the parameters are
\[
\mathcal E=2\cos k,
\qquad
\lambda=\sin k.
\]
Substituting these expressions into
\eqref{eq:maryland-LE}, we obtain
\begin{equation}
\begin{aligned}
\gamma(k)
=
\operatorname{arcosh}\Bigg(
\frac{1}{4}\Big[
&\sqrt{(2+2\cos k)^2+\sin^2 k}\\
+&\sqrt{(2-2\cos k)^2+\sin^2 k}
\Big]
\Bigg).
\end{aligned}
\label{eq:explicit-LE}
\end{equation}
In particular, we see that
\[\notag
\gamma(k)>0.
\]

\medskip

\section{Fourier Analysis of the Maryland Model}

We now study the discrete operator obtained from the
reduction of the quantum graph problem. For each
$k\in(0,\pi)$, consider the Maryland operator
$\mathcal H_k$ on $\ell^2(\mathbb Z)$, defined by
\[
(\mathcal H_k u)_n
=
u_{n+1}+u_{n-1}
+\sin k\,\tan(kn)u_n,
\qquad n\in\mathbb Z.
\]

The corresponding eigenvalue equation is
\[
\mathcal H_k u=2\cos k\,u.
\]

Our objective is to construct, for almost every
$k\in(0,\pi)$, an exponentially decaying solution of
the inhomogeneous equation
\[
(\mathcal H_k-2\cos k)u=\delta_0,
\]
where $\delta_0$ denotes the standard basis vector
supported at the origin: 
\[
(\delta_0)_n=
\begin{cases}
1,&n=0,\\
0,&n\neq0.
\end{cases}
\]

The existence of such a solution will be established
using Fourier analysis and suitable estimates on
small denominators. In particular, we will construct
a full-measure set of wave numbers on which the
Fourier coefficients of the solution decay
exponentially.

The resulting decay estimates will subsequently be
used to establish the required Green function bounds
for the original quantum graph.

\subsection{Full-Measure Small-Divisor Estimates}

Before proving the quantization condition, we isolate a full-measure set of wave numbers $k \in (0,\pi)$ on which all small denominators satisfy subexponential lower bounds. 
Define  the function
\[
\zeta_0(k) = 
\frac{1}{\pi}
\arctan\left(
\frac{2\cos(k)}{|\sin(k)|}
\tanh\gamma(k)
\right),
\]
where \(\gamma(k)\) is the Lyapunov exponent defined in  \eqref{eq:explicit-LE}.

\begin{Lemma}[Borel--Cantelli Denominator Bounds]
\label{lem:borel-cantelli}
Fix $c > 0$. There exists a subset $\Omega \subset (0,\pi)$ of full Lebesgue measure (i.e., $|(0,\pi) \setminus \Omega| = 0$) such that for every $k \in \Omega$, we have $\alpha = k/\pi \notin \mathbb{Q}$, $\mathcal{E} = 2\cos k \notin \sigma_{\mathrm{pp}}(\mathcal{H}_k)$, and there exist constants $C_1(k), C_2(k), C_3(k) > 0$ such that:
\begin{align}
\left|e^{-2\pi i j\alpha} - 1\right| &\geq C_1(k) e^{-c\sqrt{|j|}} \qquad \text{for all } j \in \mathbb{Z}\setminus\{0\},
\label{eq:bc-cocycle} \\
\left|e^{-2\pi i \zeta_0(k)} - e^{-2\pi i m\alpha}\right| &\geq C_2(k) e^{-c\sqrt{|m|}} \qquad \text{for all } m \in \mathbb{Z}.
\label{eq:bc-shift}\\
|\cos(kn)|
&\geq C_3(k)e^{-c\sqrt{2|n|}}, \qquad \text{for all } n \in \mathbb{Z}.
\label{BC3}
\end{align}
\end{Lemma}

\begin{proof}
For each integer $j \neq 0$, let $E_j = \{k \in (0,\pi) : \|jk/\pi\|_{\mathbb{R}/\mathbb{Z}} < e^{-c\sqrt{|j|}}\}$. Since $k \mapsto jk/\pi$ is linear with slope $j/\pi$, the Lebesgue measure of $E_j$ is $|E_j| = 2\pi e^{-c\sqrt{|j|}}$. Because $\sum_{j \neq 0} e^{-c\sqrt{|j|}} < \infty$, the Borel--Cantelli lemma implies that for almost every $k \in (0,\pi)$, $\|j\alpha\|_{\mathbb{R}/\mathbb{Z}} \geq e^{-c\sqrt{|j|}}$ for all sufficiently large $|j|$. Combining this with $\alpha \notin \mathbb{Q}$ for all remaining $j \neq 0$ yields \eqref{eq:bc-cocycle}.

Similarly, since $\zeta_0(k)$ is smooth (in fact, real analytic) on $(0,\pi)$, the derivative $\zeta_0'(k)$ is bounded on compact subintervals $[a,b] \subset (0,\pi)$ by some constant $M_{a,b} > 0$. For $m \in \mathbb{Z}$ with $|m| \geq 2\pi M_{a,b}$, the function $f_m(k) = \zeta_0(k) - m\frac{k}{\pi}$ satisfies $|f_m'(k)| \geq \frac{|m|}{2\pi}$ on $[a,b]$. Consequently, $f_m$ is monotone on $[a,b]$ and winds around $\mathbb{R}/\mathbb{Z}$ at most $O(|m|)$ times, so the measure of
\[
F_m = \left\{k \in [a,b] : \|f_m(k)\|_{\mathbb{R}/\mathbb{Z}} < e^{-c\sqrt{|m|}}\right\}
\]
satisfies $|F_m| \leq C_{a,b} e^{-c\sqrt{|m|}}$. Since $\sum_{m \neq 0} e^{-c\sqrt{|m|}} < \infty$, the Borel--Cantelli lemma gives $\|f_m(k)\|_{\mathbb{R}/\mathbb{Z}} \geq e^{-c\sqrt{|m|}}$ for all sufficiently large $|m|$ for almost every $k \in [a,b]$. Exhausting $(0,\pi)$ by compact subintervals and excluding the countable set where $f_m(k) \in \mathbb{Z}$ for some $m \in \mathbb{Z}$ (which corresponds to $\mathcal{E} = 2\cos k \in \sigma_{\mathrm{pp}}(\mathcal{H}_k)$) yields \eqref{eq:bc-shift} on a subset $\Omega \subset (0,\pi)$ of full measure.

The established estimate \eqref{eq:bc-cocycle} implies \eqref{BC3}. Indeed, taking \(j=2n\) in
\[\notag
|e^{-2\pi i j\alpha}-1|
\geq C_1(k)e^{-c\sqrt{|j|}},
\]
we get
\[\notag
|e^{-4\pi i n\alpha}-1|
\geq C_1(k)e^{-c\sqrt{2n}}.
\]
Using the identities
\[\notag
|e^{-4\pi i n\alpha}-1|
=2|\sin(2kn)|,
\]
and
\[\notag
|\sin(2kn)|=2|\sin(kn)\cos(kn)|,
\]
we obtain that 
\[
\notag
|\cos(kn)|
\geq \frac{C_1(k)}{4}e^{-c\sqrt{2n}}.
\]
This is precisely the estimate we need!
\end{proof}

\subsection{Fourier Analysis and Exponential Decay}

The goal of this subsection is to explain how Fourier analysis turns
the inhomogeneous Maryland equation into a problem that can be solved
through a cohomological conjugacy. The arithmetic estimates from
Lemma~1 are essential: they control the small denominators that arise
in this conjugacy and make it possible to retain analyticity. That
analyticity, in turn, is the source of exponential decay in the lattice
variable.

For $k\in(0,\pi)$, consider the Maryland operator $\mathcal H_k$
on $\ell^2(\mathbb Z)$, defined by
\[
(\mathcal H_k u)_n
=
u_{n+1}+u_{n-1}+\sin k\,\tan(kn)u_n,
\qquad n\in\mathbb Z.
\]
We equip $\mathcal H_k$ with its maximal operator domain
\[
\mathcal D(\mathcal H_k)
=
\left\{
u\in\ell^2(\mathbb Z):
\bigl(u_{n+1}+u_{n-1}
+\sin k\,\tan(kn)u_n\bigr)_{n\in\mathbb Z}
\in\ell^2(\mathbb Z)
\right\}.
\]

Our main result shows that, for almost every $k$, the equation at
energy $2\cos k$ with a point source at the origin has a solution
that decays exponentially in both lattice directions.

\begin{theorem}
\label{thm:exponentially-decaying-inhomogeneous-solution}
Let $\Omega\subset(0,\pi)$ be the full-measure set constructed
in Lemma~1. Then, for every $k\in\Omega$, there exist constants
$C(k)>0$ and $\beta(k)>0$, and a sequence
$u=(u_n)_{n\in\mathbb Z}\in\mathcal D(\mathcal H_k)$ such that
\[
(\mathcal H_k-2\cos k)u=\delta_0,
\]
and
\[
|u_n|\leq C(k)e^{-\beta(k)|n|},
\qquad n\in\mathbb Z.
\]
In particular, the inhomogeneous equation admits an
exponentially decaying solution for Lebesgue-almost every
$k\in(0,\pi)$.
\end{theorem}

\begin{proof}
Fix $k\in\Omega$ for the remainder of the proof, and write
\[
\alpha=\frac{k}{\pi},\qquad \mathcal{E}=2\cos k.
\]
We begin by separating the bounded hopping term from the
quasiperiodic potential. Introduce the bounded self-adjoint operator
\[
B_1=\frac{1}{\sin k}(E-\Delta),
\qquad
(\Delta u)_n=u_{n+1}+u_{n-1},
\]
together with the multiplication operator
\[
(B_2u)_n=\tan(\pi n\alpha)u_n.
\]
In this notation, the equation we seek to solve takes the form
\[
B_1u=B_2u-\frac{1}{\sin k}\delta_0.
\]
The Cayley transform is the key change of variables. It converts
the self-adjoint operators into unitary expressions and will expose
the underlying rotation once we pass to Fourier space. Set
\[
c=(1+iB_1)u.
\]
Then
\[
c=(1+iB_2)u-\frac{i}{\sin k}\delta_0.
\]
Using the identity
\[
(1-iB_1)u=(1-iB_2)u+\frac{i}{\sin k}\delta_0,
\]
we obtain
\[
\left(\frac{1-iB_1}{1+iB_1}c\right)_n
=
e^{-2\pi in\alpha}c_n
+\frac{2i}{\sin k}\delta_{n,0}.
\]
Now take the Fourier transform
\[
\widehat c(x)=\sum_{n\in\mathbb Z}c_ne^{-2\pi inx},
\]
the operator identity becomes the scalar functional equation
\begin{equation}
q(x)\widehat c(x)
=
\widehat c(x+\alpha)+\frac{2i}{\sin k},
\label{eq:fourier-inhomogeneous}
\end{equation}
where
\[
q(x)=\frac{
\sin k-2i\bigl(\cos k-\cos(2\pi x)\bigr)
}{
\sin k+2i\bigl(\cos k-\cos(2\pi x)\bigr)
}=e^{-2\pi i\zeta(x)}
\]
and
\[
\zeta(x)=\frac1\pi
\arctan\left(
\frac{2(\cos k-\cos(2\pi x))}{\sin k}
\right).
\]
The phase function $\zeta$ has an explicit Fourier expansion.
Its nonzero Fourier coefficients are
\begin{equation}\label{eq:zeta-coefficients-perturbed} 
\zeta_j=
\frac{(-1)^j}{j\pi}e^{-\gamma(k)|j|}
\sin\left(\pi j\left(\zeta_0+\frac12\right)\right),
\qquad j\ne0,
\end{equation}
where $\zeta_0=\zeta_0(k)$.
To derive this expansion, introduce the unique complex number $a$
with $|a|<1$ satisfying
\[
a+\frac1a=2\cos k-i\sin k.
\]
Then $|a|=e^{-\gamma(k)}$, $
\arg(a)=\frac{\pi}{2}-\pi\zeta_0(k)
$,  and
\[
q(x)=
-\frac{a}{\overline a}
\frac{
(1-\overline a z)(1-\overline a z^{-1})
}{
(1-az)(1-az^{-1})
}.
\]
where $z=e^{2\pi ix}$. Expanding $\log q$ in a Taylor series
in $z$ and comparing Fourier coefficients gives
\eqref{eq:zeta-coefficients-perturbed}.

We now use the arithmetic information built into the full-measure
set $\Omega$. Estimate~(9) controls the denominators in the
cohomological equation
\[
\psi(x+\alpha)-\psi(x)=\zeta(x)-\zeta_0
\]
and guarantees a real-analytic solution. Its Fourier coefficients
are given by
\begin{equation}\label{eq:psi-perturbed} 
\psi_j=
\frac{\zeta_j}{e^{-2\pi ij\alpha}-1},
\qquad j\ne0,
\end{equation}
and $\psi_0=0$.
The important point is that this solution still has exponentially
decaying Fourier coefficients, despite the small denominators.
Indeed, the explicit formula for $\zeta_j$ gives
$|\zeta_j|\leq \frac{1}{\pi |j|}e^{-\gamma(k)|j|}$, with
$\gamma(k)>0$. Combining this estimate with
\eqref{eq:psi-perturbed} and the Borel--Cantelli bound
\eqref{eq:bc-cocycle}, we obtain
\[
|\psi_j| \leq \frac{e^{-\gamma(k)|j|}}{\pi |j| C_1(k) e^{-c\sqrt{|j|}}} \leq C e^{-\rho  |j|} \qquad (j \neq 0)
\]
for any fixed $0<\rho<\gamma(k)$, since
$c\sqrt{|j|}=o(|j|)$ as $|j|\to\infty$. Thus the subexponential
loss from the small denominator is dominated by the original
exponential factor. In particular, for every such $\rho$, there is a constant
$C_\rho>0$ such that
\[
|\psi_j|\leq C_\rho e^{-\rho|j|}.
\]

The cohomological equation now removes the $x$-dependent part of
the phase. Indeed,
\[
q(x)=e^{-2\pi i\zeta_0}
e^{-2\pi i(\psi(x+\alpha)-\psi(x))}.
\]
With the change of unknown
\[
\widetilde c(x)=e^{2\pi i\psi(x)}\widehat c(x),
\]
equation \eqref{eq:fourier-inhomogeneous} becomes
\[
e^{-2\pi i\zeta_0}\widetilde c(x)
-\widetilde c(x+\alpha)
=
\frac{2i}{\sin k}e^{2\pi i\psi(x+\alpha)}.
\label{eq:straightened-inhomogeneous}
\]

We can now solve the conjugated equation coefficient by coefficient.
Write
\[
e^{2\pi i\psi(x)}
=
\sum_{m\in\mathbb Z}\eta_m e^{-2\pi imx},
\qquad
\widetilde c(x)
=
\sum_{m\in\mathbb Z}\widetilde c_m e^{-2\pi imx}.
\]
Comparing Fourier coefficients in
\eqref{eq:straightened-inhomogeneous} gives
\[
\widetilde c_m
=
\frac{2i}{\sin k}
\frac{\eta_m e^{-2\pi im\alpha}}
{e^{-2\pi i\zeta_0}-e^{-2\pi im\alpha}},
\qquad m\in\mathbb Z.
\label{eq:fourier-coefficients-solution}
\]

Because $\psi$ is real analytic, its exponential is real analytic
as well. Thus there are constants
$C_1,\rho_1>0$ such that
\[
|\eta_m|\leq C_1e^{-\rho_1|m|}.
\]
The remaining denominator is controlled by estimate~(10), which
gives
\[
|e^{-2\pi i\zeta_0}-e^{-2\pi im\alpha}|
\geq C_2(k)e^{-c\sqrt{|m|}}.
\]
Combining the numerator and denominator estimates, we find
\[
|\widetilde c_m|
\leq C_3e^{-\rho_1|m|+c\sqrt{|m|}}.
\]
The factor $e^{c\sqrt{|m|}}$ is only subexponential, so it cannot
destroy the exponential decay. Hence, for some $\rho_2>0$,
\[
|\widetilde c_m|\leq C_4e^{-\rho_2|m|}.
\]

We have therefore recovered exponential decay for the Fourier
coefficients of $\widetilde c$. Equivalently,
$\widetilde c$ extends analytically to a complex neighborhood of
the real axis. Since $\psi$ is analytic in such a neighborhood too,
the same holds for
\[
\widehat c(x)=e^{-2\pi i\psi(x)}\widetilde c(x).
\]
Analyticity in a strip now gives exponential decay of the Fourier
coefficients. In particular, for some $C_5>0$ and $\rho_3>0$,
\[
|c_n|\leq C_5e^{-\rho_3|n|}.
\]

It remains to undo the first change of variables and recover the
solution $u$. Define
\[
u=(1+iB_1)^{-1}c.
\]
In Fourier space, the operator $(1+iB_1)^{-1}$ acts by
multiplication with
\[
\frac{1}{
1+i(2\cos k-2\cos(2\pi x))/\sin k}.
\]
This multiplier is analytic in a complex neighborhood of the
real axis. Multiplying by it therefore preserves analyticity in a
(possibly smaller) strip. It follows that the Fourier coefficients
of
\[\widehat{u}(x)=
\frac{\widehat{c}(x)}{
1+i(2\cos k-2\cos(2\pi x))/\sin k}.
\]
decay exponentially. Since
$\widehat{u}=\sum_{n\in\mathbb Z}u_ne^{-2\pi inx}$, there are
constants $C>0$ and $\beta>0$ such that
\[
|u_n|\leq Ce^{-\beta|n|},
\qquad n\in\mathbb Z.
\]

We finally verify that the constructed sequence belongs to the
maximal domain of $\mathcal H_k$. Estimate~(11) yields
\[
|\cos(kn)|\geq C_3(k)e^{-c\sqrt{2|n|}}.
\]
In particular,
\[
|\tan(kn)|\leq C_6e^{c\sqrt{2|n|}}.
\]
Thus the potential grows at most subexponentially along the
lattice, while $u_n$ decays exponentially. The latter dominates
the former, and we conclude that
\[
(\tan(kn)u_n)_{n\in\mathbb Z}\in\ell^2(\mathbb Z).
\]
This proves that $u\in\mathcal D(\mathcal H_k)$ and justifies
the inverse Cayley transform. Reversing the changes of variables
above, we recover
\[
B_1u=B_2u-\frac{1}{\sin k}\delta_0,
\]
which is precisely
\[
(\mathcal H_k-2\cos k)u=\delta_0.
\]
The constructed sequence is therefore a domain element solving
the required inhomogeneous equation, with the asserted exponential
decay. This completes the proof.
\end{proof}

We also consider the inhomogeneous equation with the point source shifted to the neighbo-ring lattice site,
defined by
\[
(\delta_1)_n=\delta_{n,1}
=
\begin{cases}
1, & n=1,\\
0, & n\neq 1.
\end{cases}
\]

\begin{theorem}
\label{thm:decay-delta-one}
Let
\(\Omega\) be the full-measure set constructed in Lemma~\ref{lem:borel-cantelli}.   Then
for every \(k\in\Omega\), there exist constants \(C(k)>0\) and \(\beta(k)>0\), and a sequence 
\(v=(v_n)_{n\in\mathbb Z}\in\mathcal D(\mathcal H_k)\),  
such that
\begin{equation}
(\mathcal H_k-2\cos k)v=\delta_1
\label{eq:inhomogeneous-delta-one}
\end{equation}
and
\begin{equation*}
|v_n|\leq C(k)e^{-\beta(k)|n|},
\qquad n\in\mathbb Z.
\end{equation*}
\end{theorem}

\begin{proof}
Fix \(k\in\Omega_1\). We adapt the Fourier-transform method used in the proof of Theorem~\ref{thm:exponentially-decaying-inhomogeneous-solution}.
As before, we  introduce the operators
\[
B_1=\frac{1}{\sin k}(\mathcal{E}-\Delta),
\qquad
(B_2w)_n=\tan(\pi n\alpha)w_n.
\]
Equation \eqref{eq:inhomogeneous-delta-one} is equivalent to
\[
B_1v=B_2v-\frac{1}{\sin k}\delta_1.
\]
Define \(c=(1+iB_1)v\). Then for the Fourier series with coefficients $c_n$, we obtain
\begin{equation}
q(x)\widehat c(x)
=
\widehat c(x+\alpha)
+\frac{i(1+e^{-2ik})}{\sin k}e^{-2\pi ix},
\label{eq:fourier-source-one}
\end{equation}
where \(q(x)=e^{-2\pi i\zeta(x)}\) is the  function introduced in the preceding proof.
We now use the same solution \(\psi\) of the cohomological equation
\[
\psi(x+\alpha)-\psi(x)=\zeta(x)-\zeta_0
\]
and introduce
\[
\widetilde c(x)=e^{2\pi i\psi(x)}\widehat c(x).
\]
Then equation \eqref{eq:fourier-source-one} becomes
\begin{equation}
e^{-2\pi i\zeta_0}\widetilde c(x)
-\widetilde c(x+\alpha)
=
\frac{i(1+e^{-2ik})}{\sin k}
e^{2\pi i\psi(x+\alpha)}e^{-2\pi ix}.
\label{eq:straightened-source-one}
\end{equation}
Writing
\[
e^{2\pi i\psi(x)}
=\sum_{m\in\mathbb Z}\eta_m e^{-2\pi imx},
\qquad
\widetilde c(x)
=\sum_{m\in\mathbb Z}\widetilde c_m e^{-2\pi imx},
\]
and comparing Fourier coefficients in
\eqref{eq:straightened-source-one} we obtain
\begin{equation*}
\widetilde c_m
=
\frac{i(1+e^{-2ik})}{\sin k}
\frac{\eta_{m-1}e^{-2\pi i(m-1)\alpha}}
{e^{-2\pi i\zeta_0}-e^{-2\pi im\alpha}},
\qquad m\in\mathbb Z.
\end{equation*}
The rest of the proof is exactly the same as that  of Theorem~\ref{thm:exponentially-decaying-inhomogeneous-solution}.
\end{proof}

We now establish a relation between the two exponentially decaying
solutions constructed above. This observation will be useful in
the subsequent analysis of the Green function.

\begin{proposition}
\label{prop:nonvanishing-u-v}
Let \(u,v\in\mathcal D(\mathcal H_k)\) be exponentially decaying solutions of
\[
(\mathcal H_k-2\cos k)u=\delta_0,
\qquad
(\mathcal H_k-2\cos k)v=\delta_1.
\]
Then \(u\) and \(v\) cannot both vanish identically on the half-line \(n>1\).
\end{proposition}

\begin{proof}
For \(n\leq -1\), both \(u\) and \(v\) satisfy the same homogeneous second-order difference equation. Therefore, their discrete Wronskian
$
W_n=u_nv_{n+1}-u_{n+1}v_n
$
is independent of \(n\) on this half-line. Since both solutions decay exponentially as \(n\to-\infty\), we have
$
\lim_{n\to-\infty}W_n=0.
$
Consequently,
$
W_n=0,$ for $n\leq-1.
$
It follows that \(u\) and \(v\) are linearly dependent on the negative half-line. In particular, there exists a constant \(c\) such that
$
v_n=cu_n,$ for $n\leq0.
$

Suppose, by contradiction, that
$
u_n=v_n=0,$ for $ n>1.
$
Evaluating the respective difference equations at \(n=2\), we obtain
$
u_1=v_1=0.
$
The equation for \(u\) at \(n=1\) then gives
$
u_0=0.
$
By the linear dependence established above, this implies \(v_0=0\). On the other hand, the equation for \(v\) at \(n=1\) yields
$
v_0=1,
$
which is a contradiction.

Thus, \(u\) and \(v\) cannot both vanish identically on the half-line \(n>1\).
\end{proof}

\subsection{Exponential decay on pendant edges}

Recall that on pendant edges of the graph $\Gamma$,
\[\notag
u_n(s)=u(n)
\frac{\cos(k(n-s))}{\cos(kn)},
\qquad 0\leq s\leq n.
\]
Using the estimate   \eqref{BC3},
\[\notag
|u_n(s)|
\leq
\frac{4}{C_1(k)}
e^{c\sqrt{2n}}|u(n)|.
\]
Suppose the  values of  the eigenfunction  $u$ at  integer points  satisfy
\[\notag
|u(n)|\leq Ce^{-\beta n}.
\]
Then
\[\notag
|u_n(s)|
\leq C_4
e^{-\beta n+c\sqrt{2n}}.
\]

Since \(\sqrt n=o(n)\),  we obtain
\[\notag
|u_n(s)|\leq C_5e^{-\beta' n},
\]
for any $0<\beta'<\beta$.
This exponential decay bound holds uniformly along the entire pendant edge.

\subsection{Exponentially Decaying Solutions on the Quantum Graph}

We now combine the exponential decay estimates obtained above
with the representation of solutions on the individual edges to
establish the existence of a nontrivial exponentially decaying
solution on the entire quantum graph.

\begin{theorem}
Let \(k\in\Omega\). Then there exists a nontrivial function
\(\psi(\cdot,k)\) on the quantum graph \(\Gamma\) satisfying
\[
-\psi''(x,k)=k^2\psi(x,k)
\]
on every edge, the Kirchhoff conditions at all interior vertices,
and the Neumann conditions at the terminal endpoints of the
pendant edges. Moreover, there exist constants \(C(k)>0\) and
\(\beta(k)>0\) such that
\[
|\psi(x,k)|\leq C(k)e^{-\beta(k)x}
\]
along the horizontal backbone, and the corresponding exponential
decay holds uniformly along the pendant edges.
\end{theorem}

\section{Green Function on the Metric Quantum Graph}

We seek the Green function of the operator
\[
H_0=-\frac{d^2}{dx^2}
\]
on the semi-infinite quantum graph $\Gamma$.
It is defined as the integral kernel of   the operator
\[
(H_0-k^2)^{-1}.
\]
\subsection{The two fundamental solutions}

Let $\phi(x,k)$ be the solution of
\[
-\phi''(x,k)=k^2\phi(x,k)
\]
on every edge, satisfying:

1)  Continuity at every vertex.
2)   Kirchhoff conditions at every interior vertex.
3)  Neumann conditions at the pendant endpoints.
4) The Neumann condition at the vertex $n=0$
    \[
    \phi'(0,k)=0.
    \]
We can normalize it by setting
\[
\phi(0,k)=1.
\]

Next, let $\psi(x,k)$ denote a solution of the same homogeneous equation satisfying all Kirchhoff conditions at the vertices and the Neumann conditions on the pendant edges, and decaying exponentially at infinity along the horizontal backbone. In particular,
\[
\psi(x,k)\longrightarrow 0
\qquad (x\to+\infty).
\]
More precisely, for \(k\in\Omega\), we select the solution that is square-integrable at infinity. We emphasize that \(\psi(x,k)\) is not required to satisfy the Neumann condition at the vertex \(n=0\).

\subsection{The Wronskian}

On a horizontal edge $[n,n+1]$, define
\[
W(k)=
\phi'(x,k)\psi(x,k)
-\phi(x,k)\psi'(x,k).
\]

Since both functions satisfy
\[
u''+k^2u=0,
\]
we have
\[
\frac{dW}{dx}=0.
\]

Thus $W(k)$ is constant along each horizontal interval. Moreover, the Kirchhoff conditions ensure that the corresponding Wronskian is conserved when passing from one horizontal interval to the next.

Hence we can write simply \[W(k)=-\psi'(0,k).\]

\subsection{Green function on the horizontal backbone}

For two points $x,y$ belonging to the horizontal backbone, the Green function is
\[
G(x,y;k)=
\frac{1}{W(k)}
\begin{cases}
\phi(x,k)\psi(y,k),&x\leq y,\\[2mm]
\phi(y,k)\psi(x,k),&x\geq y.
\end{cases}
\]

This is the desired representation in terms of the two solutions.

\subsection{A Remark on the Green Function on Pendant Edges}

The Green function representation obtained above also applies when one of the points belongs to a pendant edge. In particular, let \(y\in[0,1)\) belong to the first horizontal edge, and let \(x\) belong to a pendant edge attached to a vertex \(n\geq1\). Since the pendant edge lies beyond \(y\) along the graph, we have
\[
G(x,y;k)=\frac{1}{W(k)}\phi(y,k)\psi(x,k).
\]

\section{Pure point spectrum}

We  formulate the following  result whose  proof is  now obvious:

\begin{proposition}
Let $H_t$ be the Schr\"odinger operator on the  quantum graph $\Gamma$.
Suppose that $k\in \Omega$. 
Then,  the Green function
satisfies
\[
\int_\Gamma \Bigl|\int_0^1 G(x,y;k)\,dy \Bigr|^2\,dx<\infty.
\]
\end{proposition}

\subsection{The Spectral Representation}

Let $H_0$ be the self-adjoint quantum-graph operator, and let
$\phi(x,k)$ be the solution satisfying the left Neumann  boundary
condition at the vertex $n=0$
\[\notag
-\phi''(x,k)=k^2\phi(x,k), \qquad
\phi'(0,k)=0, \qquad
\phi(0,k)=1.
\]
For $f\in L^2(\Gamma)$, supported on the first edge, define
\[\notag
F_f(k)=\int_0^1 f(x)\overline{\phi(x,k)}\,dx=\int_0^1 f(x)\cos (kx)\, dx.
\]
This is the spectral transform of $f$.
The cyclicity
criterion is
\[\notag
f \text{ is cyclic}
\iff
F_f(k)\neq 0
\quad \text{for } \mu\text{-almost every }k^2,
\]
where $\mu$ is the spectral measure associated with the boundary
solution.
Notice that this condition is stronger than requiring
$F_f$ not to be identically zero.

\subsection{A Particularly Convenient Choice}

We can choose
\begin{equation}\notag
f(x)=\mathbf{1}_{[0,1]}(x).
\end{equation}
This is a legitimate element of $L^2(\Gamma)$.
Its spectral transform is
\[\notag
F_f(k)=\int_0^1\cos(kx)\,dx
=
\frac{\sin k}{k}
\]

This is an analytic function of $k$ whose  zeros are the isolated points $\pi m$ with $m\in {\Bbb Z}\setminus\{0\}$.
If the spectral measure of the set of integer multiples of $\pi$ equals zero,  then $f$ is cyclic.

On the other hand,
if \(k=m\pi\), the horizontal-edge solutions have the form
\[
u(x)=A_n\cos(m\pi(x-n))
+B_n\sin(m\pi(x-n)).
\]
Since \(\sin(m\pi)=0\), the usual reduction involving division by \(\sin k\) is not valid.
Instead, continuity gives
\[
u(n+1)=(-1)^m u(n).
\]
Therefore, $u$  cannot be an eigenfunction of $H_0$, because  it is not square integrable.
Thus, the characteristic function of the
first edge is cyclic.

\subsection{Consequence for the Simon--Wolff Criterion}

Once cyclicity is established, we can use the Simon--Wolff
lemma.
The rank-one perturbation method and its application
to localization are developed in
\cite{SimonWolff1986}.
\begin{lemma}[Simon--Wolff lemma]
Let $\frak{H}$ be a separable Hilbert space, let $H_0$ be a
self-adjoint operator on $\frak{H}$, and let $f\in\frak{H}$
be a cyclic vector for $H_0$. Consider the rank-one perturbation
\[
H_t=H_0+t
\langle \,\cdot\,,f\rangle f,
\qquad  t\in\mathbb{R}.
\]
Let $\frak{B}\subset\mathbb{R}$ be a Borel set. If
\[
\liminf_{\varepsilon\downarrow 0}
\left\|
(H_0-E-i\varepsilon)^{-1}f
\right\|^2<\infty
\]
for Lebesgue-almost every $E\in \frak{B}$, then, for Lebesgue-almost
every $t\in\mathbb{R}$, the operator $H_t$
has pure point spectrum on $\frak{B}$.
\end{lemma}
For the chosen vector $f=\mathbf{1}_{[0,1]}$, we need
\begin{equation}
\notag
\int_\Gamma
\left|
\int_0^1 G(x,y;k)\,dy
\right|^2 dx<\infty
\end{equation}
for almost every energy $E=k^2$ in the interval under consideration.

This is the appropriate Green-function condition for the
rank-one perturbation
$H_t$.
The Simon--Wolff lemma then gives pure point spectrum for
Lebesgue-almost every perturbation parameter $t$.

\subsection{Exponential decay of eigenfunctions}

Let us show that for almost every $t$,  the nonnegative  eigenvalues   of $H_t$ obey the condition $\sqrt{E}\in \Omega$ (mod $\pi$). 
For that purpose,  we use the following  statement.
\begin{lemma}[Spectral averaging]
Let $H_0$ be a self-adjoint operator on a Hilbert space
$\frak{H}$, and let $f\in\frak{H}$ be a normalized vector.
Consider the rank-one perturbation
\[
H_t=H_0+t|f\rangle\langle f|,
\qquad t\in\mathbb{R}.
\]
Let $E_t(B)$ denote the spectral projection of $H_t$
associated with a Borel set $B\subset\mathbb{R}$.
Then
\[
\int_{\mathbb{R}}
\langle f,E_t(B)f\rangle\,dt=|B|,
\]
where $|B|$ denotes the Lebesgue measure of $B$.
\end{lemma}

\begin{corollary}
Let $B\subset\mathbb{R}$ be a Borel set of Lebesgue
measure zero. Then, for Lebesgue-almost every
$t\in\mathbb{R}$,
\[
\langle f,E_t(B)f\rangle=0.
\]
\end{corollary}

\begin{proof}
By the spectral averaging lemma, we have
\[
\int_{\mathbb{R}}
\langle f,E_t(B)f\rangle\,dt
=|B|=0.
\]
Since $E_t(B)$ is an orthogonal projection,
\[
\langle f,E_t(B)f\rangle
=\|E_t(B)f\|^2\geq 0.
\]
It follows that
\[
E_t(B)f=0
\]
for Lebesgue-almost every $t\in\mathbb{R}$.
Consequently,
\[
\langle f,E_t(B)f\rangle=0
\]
for Lebesgue-almost every $t\in\mathbb{R}$.
\end{proof}

\begin{corollary}
Assume, in addition, that $f$ is a cyclic vector for
$H_t$ for Lebesgue-almost every $t\in\mathbb{R}$.
Then, for every Borel set $B\subset\mathbb{R}$ of
Lebesgue measure zero, we have
\[
E_t(B)=0
\]
for Lebesgue-almost every $t\in\mathbb{R}$.
\end{corollary}

\begin{proof}
By the preceding corollary,
\[
E_t(B)f=0
\]
for almost every $t$. Since $f$ is cyclic for $H_t$,
the subspace generated by
\[
\{g(H_t)f:g\in C_0(\mathbb{R})\}
\]
is dense in $\frak{H}$.
Because $E_t(B)$ commutes with the spectral projections
of $H_t$, we obtain
\[
E_t(B)g(H_t)f
=g(H_t)E_t(B)f=0.
\]
By density and boundedness of $E_t(B)$, it follows that
\[
E_t(B)=0.
\]
The assertion follows immediately.
\end{proof}

In our problem,  $f=\chi$, and
\[
H_t=H_0+t|\chi\rangle\langle\chi|.
\]
The second resolvent identity gives
\[
(H_t-z)^{-1}\chi
=
\frac{(H_0-z)^{-1}\chi}
{1+t\langle\chi,(H_0-z)^{-1}\chi\rangle},
\]
whenever the denominator is nonzero.
More precisely, the rank-one resolvent identity implies
\[
(H_t-z)^{-1}\chi
=
\frac{1}{1+tF_0(z)}(H_0-z)^{-1}\chi,
\]
where
\[
F_0(z)=\langle\chi,(H_0-z)^{-1}\chi\rangle.
\]
The vector $\chi$ is cyclic for a self-adjoint operator $H$  if and only if the closed linear span of its resolvent vectors
\[
\{(H-z)^{-1}\chi:z\in\mathbb C\setminus\mathbb R\}
\]
is the whole Hilbert space.
Since the two resolvent vectors above are scalar multiples of each other, we obtain
\[
\overline{\operatorname{span}}
\{(H_t-z)^{-1}\chi:z\notin\mathbb R\}
=
\overline{\operatorname{span}}
\{(H_0-z)^{-1}\chi:z\notin\mathbb R\}.
\]
Therefore,
\[
\chi\text{ cyclic for }H_0
\iff
\chi\text{ cyclic for }H_t.
\]

Let $\Omega\subset(0,\pi)$ be  the full-measure 
set constructed in Lemma~\ref{lem:borel-cantelli}.
Recall that
\[
W(k)=-\psi'(0,k).
\]
We now remove from $\Omega$ the points at which the
Wronskian vanishes. 
If $W(k)=0$, then $\psi(\cdot,k)$ satisfies the Neumann
boundary condition at the vertex $n=0$. Since it is
already square-integrable at infinity and satisfies the
remaining boundary conditions, it is an eigenfunction
of $H_0$ with eigenvalue $k^2$.

Since the point spectrum of $H_0$ is at most countable,
the set of such $k$'s is countable. Removing these points
does not affect the full-measure property of $\Omega$.
Thus, replacing $\Omega$ by
\[
\Omega\setminus\{k\in\Omega:W(k)=0\},
\]
and keeping the same notation, we may assume that
\[
W(k)\neq 0,\qquad k\in\Omega.
\]
Then observe that, by Corollary~2 above, for
Lebesgue-almost every $t\in\mathbb R$, the spectrum
of $H_t$ does not charge the exceptional set
\[
B=\left\{E\geq0:
\sqrt E \pmod{\pi}\in \Omega_0\right\},
\]
where
\[
\Omega_0=(0,\pi)\setminus\Omega.
\]

Since $\Omega_0$ has Lebesgue measure zero and the map
$k\mapsto k^2$ is Lipschitz on every bounded interval,
$B$ also has Lebesgue measure zero.

By Corollary~2, for Lebesgue-almost every $t\in\mathbb R$,
\[
E_t(B)=0,
\]
where $E_t$ denotes the spectral resolution of $H_t$.
Consequently, for almost every $t$, every nonnegative
eigenvalue $E$ of $H_t$ satisfies
\[
\sqrt E\pmod{\pi}\in\Omega.
\]

Thus, throughout the remainder of the proof, we may
assume without loss of generality that the wave number
$k$ belongs to $\Omega$.

We now show that the exponential decay of the eigenfunctions
of the perturbed operator $H_t$ follows directly from the
corresponding decay of the solution $\psi(x,k)$ introduced
in the Green function representation.

Recall one more time  that
\[
H_t=H_0+tP,
\qquad
P=|\chi\rangle\langle\chi|,
\qquad
\chi=\mathbf{1}_{[0,1]}.
\]
Let $u$ be an eigenfunction of $H_t$ corresponding to
the eigenvalue $E=k^2$. Thus,
\[
(H_0+tP)u=k^2u.
\]
Equivalently,
\[
(H_0-k^2)u=-t\langle\chi,u\rangle\chi.
\]

Suppose that $k\in\Omega$ and that $k^2$ belongs to the
resolvent set of $H_0$. Applying the resolvent
$(H_0-k^2)^{-1}$, we obtain
\[
u=-t\langle\chi,u\rangle
(H_0-k^2)^{-1}\chi.
\]
In terms of the Green function, this becomes
\begin{equation}
u(x)=-t\langle\chi,u\rangle
\int_0^1G(x,y;k)\,dy.
\label{eq:eigenfunction-green}
\end{equation}

Now let $x>1$ belong to the horizontal backbone.
By the Green function representation established above,
\[
G(x,y;k)=\frac{1}{W(k)}\phi(y,k)\psi(x,k),
\qquad 0\leq y\leq1.
\]
Substituting this expression into
\eqref{eq:eigenfunction-green}, we obtain
\[
u(x)=C(k,t)\psi(x,k),
\qquad x>1,
\]
where
\[
C(k,t)=
-\frac{t\langle\chi,u\rangle}{W(k)}
\int_0^1\phi(y,k)\,dy.
\]

Thus, outside the support of the perturbation, every
eigenfunction of $H_t$ must coincide, up to a multiplicative
constant, with the square-integrable solution $\psi(x,k)$
of the unperturbed equation.

Since $\psi(x,k)$ decays exponentially along the horizontal
backbone, there exist constants $C>0$ and $\gamma>0$
such that
\[
|u(x)|\leq Ce^{-\gamma x},
\qquad x>1.
\]

$\Box$

\bigskip

\section{Concluding remarks}
The analysis presented in this paper illustrates the connection between spectral localization on metric quantum graphs and localization phenomena in discrete quasiperiodic models. The choice of linearly increasing pendant lengths leads to an energy-dependent tangent potential, which connects the reduced vertex equation to the Maryland model.
Several generalizations of this model have
also been investigated. These include the surface
Maryland model studied by Jitomirskaya and Liu
\cite{JitomirskayaLiu2016}, as well as mosaic
Maryland models studied by He and Xia
\cite{HeXia2023}. Related localization phenomena
in higher-dimensional incommensurate structures
were investigated by Fishman, Grempel, and Prange
\cite{Fishman1984}.

\bigskip

{\bf Declaration of Competing Interest}.
The author declares that he has no known competing financial interest or personal relationship that could have appeared to influence the work reported in this paper.

{\bf Data Availability}.
No data was used for the research described in the article.

\end{document}